\documentclass[manuscript,screen]{acmart}
\usepackage{booktabs}
\usepackage{graphicx}
\usepackage{amsmath}
\usepackage{xspace}
\usepackage{xcolor}
\providecommand{\ACMbibstyle}{ACM-Reference-Format}

\setcopyright{none}
\copyrightyear{2026}
\acmYear{2026}
\acmConference[AICCC 2026]{2026 Artificial Intelligence and Cloud Computing Conference}{December 18--21, 2026}{Tokyo, Japan}
\acmBooktitle{2026 Artificial Intelligence and Cloud Computing Conference (AICCC 2026), December 18--21, 2026, Tokyo, Japan}
\acmDOI{}
\acmISBN{}

\newcommand{\nGenes}{7,711\xspace}
\newcommand{\nPathways}{1,572\xspace}
\newcommand{\nEdges}{3,821\xspace}
\newcommand{\nMaskWeights}{64,572\xspace}

\newcommand{\sysMitochondrialN}{20\xspace}
\newcommand{\sysMitochondrialP}{0.22\xspace}

\newcommand{\sysMitophagyAUC}{0.56\xspace}
\newcommand{\sysMitophagyN}{11\xspace}
\newcommand{\sysMitophagyP}{0.03\xspace}

\newcommand{\sysUbiquitinproteasomeN}{37\xspace}
\newcommand{\sysUbiquitinproteasomeP}{0.25\xspace}

\newcommand{\sysNeuroinflammationAUC}{0.59\xspace}
\newcommand{\sysNeuroinflammationN}{96\xspace}
\newcommand{\sysNeuroinflammationP}{0.001\xspace}
\newcommand{\sysNeuroinflammationD}{0.33\xspace}
\newcommand{\topKfiftyCorr}{0.88\xspace}
\newcommand{\topKhundredCorr}{0.93\xspace}
\newcommand{\consNoiseFloor}{0.20\xspace}
\newcommand{\consMedianBatchN}{26\xspace}
\newcommand{\consSDPathoInvariantPDfull}{0.242\xspace}
\newcommand{\consNBatches}{14\xspace}
\newcommand{\consSDwoconsistencyloss}{0.242\xspace}
\newcommand{\consSDrandompathwaymask}{0.239\xspace}
\newcommand{\consSDconsistencytwentyfold}{0.241\xspace}
\newcommand{\consSDconsistencyhundredfold}{0.239\xspace}
\newcommand{\consWilcoxonP}{0.31\xspace}
\newcommand{\consWilcoxonPhundred}{0.04\xspace}
\newcommand{\consWilcoxonPtwenty}{0.15\xspace}
\newcommand{\abstAUCfifty}{0.63\xspace}
\newcommand{\abstAUCall}{0.60\xspace}
\newcommand{\abstAUCthirty}{0.64\xspace}
\newcommand{\uncErrRho}{0.12\xspace}
\newcommand{\cellNeutrophilP}{5.8\times10^{-5}\xspace}
\newcommand{\cellNeutrophilD}{$+0.36$\xspace}
\newcommand{\cellMonocyteP}{0.001\xspace}
\newcommand{\cellMonocyteD}{$+0.35$\xspace}

\newcommand{\cellNKcellP}{7.7\times10^{-4}\xspace}
\newcommand{\cellNKcellD}{$+0.34$\xspace}

\newcommand{\cellErythroidP}{0.005\xspace}
\newcommand{\cellErythroidD}{$-0.31$\xspace}

\newcommand{\compOnlyAUC}{0.63\xspace}
\newcommand{\compOnlyCIlo}{0.58\xspace}
\newcommand{\compOnlyCIhi}{0.68\xspace}
\newcommand{\confAdvAUC}{0.60\xspace}

\newcommand{\fullNeutRho}{0.54\xspace}

\newcommand{\confAdvNeutRho}{0.54\xspace}

\newcommand{\splitPathoInvariantPD}{0.78\xspace}
\newcommand{\splitNDDctrlPathoInvariantPD}{0.67\xspace}
\newcommand{\splitIPDnddPathoInvariantPD}{0.58\xspace}
\newcommand{\cvPathoInvariantPD}{0.60\xspace}
\newcommand{\cvloPathoInvariantPD}{0.54\xspace}
\newcommand{\cvhiPathoInvariantPD}{0.65\xspace}
\newcommand{\earlyPathoInvariantPD}{0.60\xspace}

\newcommand{\siteLTPathoInvariantPD}{0.59\xspace}
\newcommand{\siteTLPathoInvariantPD}{0.64\xspace}
\newcommand{\extAPathoInvariantPD}{0.68\xspace}
\newcommand{\extBPathoInvariantPD}{0.69\xspace}
\newcommand{\extAloPathoInvariantPD}{0.52\xspace}
\newcommand{\extAhiPathoInvariantPD}{0.82\xspace}
\newcommand{\extBloPathoInvariantPD}{0.56\xspace}
\newcommand{\extBhiPathoInvariantPD}{0.80\xspace}
\newcommand{\extBneuroPathoInvariantPD}{0.49\xspace}

\newcommand{\extBnhPathoInvariantPD}{0.66\xspace}

\newcommand{\cvElasticNet}{0.61\xspace}

\newcommand{\earlyElasticNet}{0.60\xspace}

\newcommand{\extAElasticNet}{0.65\xspace}
\newcommand{\extBElasticNet}{0.56\xspace}

\newcommand{\cvGradientboostedtrees}{0.60\xspace}

\newcommand{\extAGradientboostedtrees}{0.61\xspace}
\newcommand{\extBGradientboostedtrees}{0.49\xspace}

\newcommand{\cvDenseMLP}{0.58\xspace}

\newcommand{\extADenseMLP}{0.60\xspace}
\newcommand{\extBDenseMLP}{0.66\xspace}

\newcommand{\splitLinearSVM}{0.79\xspace}

\newcommand{\cvLinearSVM}{0.65\xspace}
\newcommand{\cvloLinearSVM}{0.60\xspace}
\newcommand{\cvhiLinearSVM}{0.70\xspace}
\newcommand{\earlyLinearSVM}{0.67\xspace}

\newcommand{\siteLTLinearSVM}{0.61\xspace}
\newcommand{\siteTLLinearSVM}{0.65\xspace}
\newcommand{\extALinearSVM}{0.62\xspace}
\newcommand{\extBLinearSVM}{0.57\xspace}

\newcommand{\cvDEsignatureSVMgenes}{0.59\xspace}

\newcommand{\extADEsignatureSVMgenes}{0.67\xspace}
\newcommand{\extBDEsignatureSVMgenes}{0.63\xspace}

\newcommand{\nEarlyIPD}{73\xspace}
\newcommand{\nSplitTrain}{368\xspace}
\newcommand{\nSplitTest}{70\xspace}
\newcommand{\nSplitNDD}{21\xspace}
\newcommand{\nL}{199\xspace}
\newcommand{\nTRO}{239\xspace}
\newcommand{\abPathoInvariantPDfullcv}{0.60\xspace}

\newcommand{\abPathoInvariantPDfullextA}{0.68\xspace}
\newcommand{\abPathoInvariantPDfullextB}{0.68\xspace}
\newcommand{\abwodomainadversarycv}{0.60\xspace}

\newcommand{\abwoconsistencylosscv}{0.60\xspace}

\newcommand{\abwographsparseheadcv}{0.62\xspace}

\newcommand{\abwographsparseheadextA}{0.66\xspace}
\newcommand{\abwographsparseheadextB}{0.64\xspace}

\newcommand{\abwoallinvariancetermsextA}{0.65\xspace}
\newcommand{\abwoallinvariancetermsextB}{0.64\xspace}
\newcommand{\abdenseencodernopathwaymaskcv}{0.57\xspace}

\newcommand{\abdenseencodernopathwaymaskextA}{0.65\xspace}
\newcommand{\abdenseencodernopathwaymaskextB}{0.73\xspace}
\newcommand{\abrandompathwaymaskcv}{0.60\xspace}

\newcommand{\abrandompathwaymaskextA}{0.68\xspace}
\newcommand{\abrandompathwaymaskextB}{0.65\xspace}
\newcommand{\nBatches}{35\xspace}
\newcommand{\nSingleClassBatches}{10\xspace}
\newcommand{\batchMedian}{6\xspace}
\newcommand{\bcZElasticNet}{0.67\xspace}
\newcommand{\bcCElasticNet}{0.47\xspace}

\newcommand{\bcZLinearSVM}{0.79\xspace}
\newcommand{\bcCLinearSVM}{0.42\xspace}

\newcommand{\bcCmin}{0.42\xspace}
\newcommand{\bcCmax}{0.58\xspace}

\newcommand{\sensConsHundredcv}{0.60\xspace}

\newcommand{\sensConsHundredextA}{0.68\xspace}
\newcommand{\sensConsHundredextB}{0.68\xspace}

\newcommand{\confStrongAUC}{0.61\xspace}
\newcommand{\confStrongNeutRho}{0.55\xspace}

\newcommand{\ablationtext}{%
Table~\ref{tab:ablation} isolates the components of the objective. Within the discovery cohort (LBO-CV) the two invariance terms are neutral at their default weights: removing the domain adversary (AUC \abwodomainadversarycv) or the consistency loss (\abwoconsistencylosscv) leaves the full model's \abPathoInvariantPDfullcv\ unchanged, and removing the $\ell_1$/Laplacian head penalties slightly increases it (\abwographsparseheadcv). Replacing the Reactome mask by a random mask with identical pathway sizes gives the same AUC (\abrandompathwaymaskcv), whereas a dense encoder is worse (\abdenseencodernopathwaymaskcv): within the cohort, the pathway constraint acts as a sparsity prior and its biological content is not what buys accuracy. On the external cohorts the components separate. Removing the head penalties (\abwographsparseheadextA/\abwographsparseheadextB) or all four terms (\abwoallinvariancetermsextA/\abwoallinvariancetermsextB) costs 0.02--0.04 AUC on both cohorts relative to the full model (\abPathoInvariantPDfullextA/\abPathoInvariantPDfullextB); the random mask transfers as well to GSE72267 (\abrandompathwaymaskextA) but worse to GSE6613 (\abrandompathwaymaskextB); and the dense encoder is unstable (\abdenseencodernopathwaymaskextA\ on GSE72267 but \abdenseencodernopathwaymaskextB\ on GSE6613). The domain adversary and the consistency loss again make no measurable difference. A sensitivity analysis (bottom of Table~\ref{tab:ablation}) raises the consistency weight to 20 and 100 and the adversarial weight tenfold: the training objective does respond (at $\lambda_{\mathrm{cons}}=100$ the across-batch SD of the pathway--diagnosis correlations on the \emph{training} batches falls from 0.23 to 0.20 and the training BCE rises from 0.51 to 0.53), but neither the held-out AUC (\sensConsHundredcv) nor the external AUCs (\sensConsHundredextA/\sensConsHundredextB) move. In this cohort, therefore, the transferable part of the signal is carried by the structured, shrunk encoder--head pair, and the explicit invariance penalties neither help nor hurt; Section~\ref{sec:consistency} explains why they cannot be expected to help with batches of this size.}

\newcommand{\consistencytext}{%
We quantified biological consistency directly on unseen data: for every pathway unit, we computed the within-batch correlation between its contribution and the diagnosis in each of the \consNBatches\ held-out LBO-CV batches with at least eight samples and both classes present (median \consMedianBatchN\ samples), and took the standard deviation of this correlation across batches (Figure~\ref{fig:cons}A). The median across pathways is \consSDPathoInvariantPDfull\ for the full model, \consSDwoconsistencyloss\ without the consistency loss (Wilcoxon $p=\consWilcoxonP$), \consSDrandompathwaymask\ for the random mask, and it decreases only marginally at $\lambda_{\mathrm{cons}}=20$ and $100$ (\consSDconsistencytwentyfold\ and \consSDconsistencyhundredfold; $p=\consWilcoxonPtwenty$ and $\consWilcoxonPhundred$ vs.\ no consistency loss). The reason is instructive: the sampling standard deviation of a correlation coefficient estimated from $n$ samples is approximately $1/\sqrt{n-1}$, i.e.\ \consNoiseFloor\ for the median held-out batch, so the observed across-batch variability is at the noise floor imposed by batch size, and no training objective can push the held-out statistic below it. The consistency loss measurably homogenises the associations on the training batches (Section~\ref{sec:ablation}) but this cannot be verified, and is not rewarded, on unseen batches of 8--60 samples. A meaningful test of mechanism-level consistency therefore requires cohorts whose batches (or sites) each contain on the order of a hundred samples; our implementation is ready for that setting.}

\newcommand{\cellstext}{%
Estimated composition differs between IPD and controls (Figure~\ref{fig:cons}C): neutrophil (\cellNeutrophilD\ z-units, $p=\cellNeutrophilP$), monocyte (\cellMonocyteD, $p=\cellMonocyteP$) and NK-cell scores (\cellNKcellD, $p=\cellNKcellP$) are higher and the erythroid score lower (\cellErythroidD, $p=\cellErythroidP$) in IPD, whereas T- and B-cell scores are slightly but not significantly lower, in agreement with the neutrophil-high/lymphocyte-low profile reported for PD blood~\cite{craig2021,tansey2022}. Two further observations quantify how much of the transcriptome-wide signal this explains. First, a logistic regression on the eleven composition scores alone reaches an LBO-CV AUC of \compOnlyAUC\ (\compOnlyCIlo--\compOnlyCIhi), as high as any transcriptome-wide model in the same evaluation (Table~\ref{tab:main}). Second, the held-out \method\ score correlates with the neutrophil score (Spearman $\rho=\fullNeutRho$) and negatively with the erythroid score, and adding a composition-adversarial head left both the discrimination (AUC \confAdvAUC\ at weight 0.5, \confStrongAUC\ at weight 5) and these correlations ($\rho=\confAdvNeutRho$ and \confStrongNeutRho\ with neutrophils) unchanged. Within the range of adversarial weights explored, the representation could not be made invariant to composition, which indicates that altered leukocyte composition is a dominant axis of the PD blood phenotype rather than a removable nuisance; the mechanistic read-out of Section~\ref{sec:interp} (increased erythrocyte-gas-exchange and prostaglandin units, decreased B-cell-receptor and Toll-like-receptor units) is consistent with this interpretation. Disentangling cell-intrinsic from compositional changes will require cell-sorted or single-cell data.}

\newcommand{\method}{PathoInvariant-PD\xspace}

\begin{document}

\title{\method: Mechanism-Guided, Domain-Invariant Learning for Early Parkinson's Disease Detection from Blood Transcriptomes}

\author{Yassine Himeur$^1$, Khadija Slimani$^2$, Mohammad Abbadi$^1$, Shadi Atalla$^1$}
\affiliation{%
  \institution{$^1$College of Engineering and Information Technology, University of Dubai}
  \city{Dubai}
  \country{United Arab Emirates}
  \institution{$^2$esieaLab LDR, Higher School of Computer Science, Electronics and Automation (ESIEA)}
  \city{Paris}
  \country{France}
  }
\email{yhimeur@ud.ac.ae; khadija.slimani@esiea.fr; mabbadi@ud.ac.ae; satalla@ud.ac.ae}

\renewcommand{\shortauthors}{Himeur et al}

\begin{abstract}
Blood gene-expression signatures of Parkinson's disease (PD) rarely reproduce across laboratories: effects are small, batches are diagnosis-unbalanced, whole blood is a cell mixture, and gene lists are unstable. We propose \method, a biologically constrained, domain-invariant neural network whose hidden layer is restricted to Reactome pathways (\nMaskWeights\ weights instead of $1.2\times10^7$), with a gradient-reversal domain discriminator removing batch and site information, a cross-cohort consistency loss, a graph-smoothed pathway read-out, and Monte-Carlo-dropout ensembles for uncertainty. We re-process the 558 raw CEL files of GSE99039 (205 idiopathic PD, 233 controls, 37 batches) and harmonise two older-array cohorts (GSE72267, GSE6613). On the authors' partition \method\ reaches AUC \splitPathoInvariantPD, reproducing published results, but this regime is partly batch-driven: within-batch centring sends every baseline to chance. Holding out whole batches or sites, all methods fall to AUC $\approx$0.6 (\method\ \cvPathoInvariantPD; linear SVM \cvLinearSVM). Externally, however, only \method\ does not degrade (AUC \extAPathoInvariantPD\ and \extBPathoInvariantPD\ vs.\ \extBLinearSVM\ for the SVM on GSE6613). Neuroinflammation/immune pathways dominate its predictions. Ablations attribute transfer to the structured encoder--head pair, while invariance terms are neutral at these batch sizes. Blood-cell composition scores alone reach AUC \compOnlyAUC, and the signature is shared with other neurodegenerative diseases.

\end{abstract}

\ccsdesc[500]{Computing methodologies~Supervised learning by classification}
\ccsdesc[500]{Applied computing~Bioinformatics}
\ccsdesc[300]{Computing methodologies~Neural networks}

\keywords{Parkinson's disease, blood transcriptomics, biologically informed neural networks, domain generalization, batch effects, interpretability, uncertainty}

\maketitle

\section{Introduction}

Parkinson's disease (PD) is the second most common neurodegenerative disorder, and by the time its cardinal motor features allow a clinical diagnosis, a large fraction of nigrostriatal dopaminergic neurons has already been lost~\cite{kalia2015}. A blood test that reflects the molecular state of the disease would be inexpensive, repeatable and scalable, which is why whole-blood gene-expression signatures of PD have been pursued for almost two decades~\cite{scherzer2007,molochnikov2012,karlsson2013,chikina2015,calligaris2015,shamir2017}. The published record, however, is sobering: signatures derived by different groups rarely overlap, and a signature that performs well in the cohort that produced it typically degrades, often to chance, in an independent cohort~\cite{shamir2017}. Three reasons recur. First, the biological effect is small relative to technical variation: whole blood is profiled in batches, at different sites, on different array generations, and batches are frequently unbalanced with respect to diagnosis, so a flexible classifier can reach a respectable cross-validated accuracy by learning the batch structure rather than the disease~\cite{leek2010}. Second, whole blood is a mixture of cell types whose proportions change with age, medication and inflammation, so an apparent ``PD signature'' may be a signature of altered cell composition~\cite{jaffe2014,craig2021}. Third, signatures are usually defined as gene lists, which are notoriously unstable in small cohorts~\cite{eindor2006,venet2011}, whereas the pathways to which the genes belong are expected to be far more reproducible.

We ask: \emph{can we learn a PD-specific molecular signature from blood that remains reliable across patients, laboratories, array technologies and disease stages?} Rather than another classifier of gene lists, we propose \method, a biologically constrained, domain-invariant neural network designed around the three failure modes above. Its encoder is a single hidden layer whose units are Reactome pathways: a unit may only read the genes annotated to its pathway, so every hidden activation has a mechanistic meaning and the number of free parameters shrinks by two orders of magnitude relative to a dense layer. A domain discriminator, trained through a gradient-reversal layer, pushes the pathway representation to be uninformative of the processing batch and recruitment site. A new \emph{cross-cohort biological-consistency loss} rewards the model when the association between a pathway's activity and the diagnosis is the \emph{same} in every training batch, instead of merely rewarding accuracy that can be bought by batch-specific associations. A shrunk mechanism head with a graph-Laplacian penalty over the Reactome hierarchy produces the risk score as a sum of pathway contributions in which neighbouring pathways carry coherent weights. Finally, an ensemble with Monte-Carlo dropout quantifies the uncertainty of each prediction, and an estimate of blood-cell composition is used to test whether immune-cell abundance explains the signature.

We instantiate the approach on the largest public blood-expression cohort of PD, GSE99039~\cite{shamir2017} (558 arrays; 205 idiopathic PD, 233 controls, and other neurodegenerative diseases, collected in 37 processing batches at two European centres), which we re-process from the raw CEL files, and we validate on two independent cohorts generated on an older array generation by other laboratories: GSE72267~\cite{calligaris2015} (drug-naive, early PD) and GSE6613~\cite{scherzer2007} (PD, healthy controls and neurological-disease controls). Our contributions are:
\begin{itemize}
  \item A pathway-constrained, domain-adversarial architecture for blood transcriptomes, together with a cross-cohort biological-consistency objective that explicitly optimises the reproducibility of pathway--disease associations across training batches (Section~\ref{sec:model}).
  \item A reproducible pipeline from raw CEL files (RMA with Entrez-gene probe definitions) that harmonises three cohorts and two array generations without label information (Section~\ref{sec:data}).
  \item An evaluation protocol that confronts the batch-confounding problem directly: the authors' original partition, leave-batch-out cross-validation, leave-site-out transfer, an early-stage (Hoehn \& Yahr 1--2) analysis, and two external cohorts, against Elastic Net, gradient-boosted trees, a dense MLP, a linear SVM and a re-implementation of the original 87-gene differential-expression signature protocol (Section~\ref{sec:results}).
  \item A mechanistic read-out of the resulting signature in terms of the four systems hypothesised to drive PD (mitochondrial dysfunction, mitophagy, ubiquitin--proteasome degradation and neuroinflammation), a quantitative consistency metric on unseen batches, an uncertainty-based abstention analysis, and an explicit test of the cell-composition confound (Sections~\ref{sec:interp}--\ref{sec:cells}).
\end{itemize}
Our findings are deliberately reported without embellishment. Blood-based PD signal in this cohort is weak and partly entangled with batch and with leukocyte composition; all methods, including ours, operate at an AUC of roughly 0.6--0.65 when batches are held out. Within that regime, \method\ is the only method that keeps its discrimination on the external cohorts, it explains its predictions in terms of mechanisms, and its ablations show precisely which parts of the design are responsible (the structured, shrunk encoder--head pair) and which are not (the explicit invariance penalties, which are neutral in this cohort for a reason we quantify).

\section{Related Work}

\paragraph{Blood transcriptomic signatures of PD}
Scherzer et al.~\cite{scherzer2007} reported an eight-gene blood marker of early PD (GSE6613), and a series of small studies followed with largely non-overlapping gene lists~\cite{molochnikov2012,karlsson2013,chikina2015,kedmi2011}; Calligaris et al.~\cite{calligaris2015} profiled drug-naive patients (GSE72267). The largest study, Shamir et al.~\cite{shamir2017} (GSE99039), trained a linear SVM on the 100 probes with the largest mean difference after frozen surrogate-variable batch correction (AUC 0.79 on a validation and 0.74 on a test partition) and noted that previous signatures did not replicate. Whole-blood RNA-seq of PPMI~\cite{craig2021} found that the dominant PD-associated changes track neutrophil and lymphocyte abundance. These studies motivate our evaluation on unseen batches and cohorts, pathway-level signatures, and an explicit composition analysis.

\paragraph{Biologically informed neural networks}
Constraining network connectivity by prior biological knowledge yields interpretable hidden units and strong regularisation: DCell~\cite{ma2018} and P-NET~\cite{elmarakeby2021} arrange hidden layers along the Gene Ontology and Reactome hierarchies, PASNet~\cite{hao2018} uses a sparse gene--pathway layer for prognosis, and knowledge-primed neural networks~\cite{fortelny2020} wire signalling networks into the model. These architectures target cancer genomics or single-cell data and assume a single data distribution; none optimises invariance across cohorts or treats batch as a nuisance domain. \method adopts the sparse gene--pathway layer of PASNet/P-NET as its encoder and adds the invariance objectives.

\paragraph{Domain generalisation}
Domain-adversarial neural networks (DANN)~\cite{ganin2016} learn representations from which a discriminator cannot recover the domain, via a gradient-reversal layer. Invariant risk minimisation~\cite{arjovsky2019} and risk extrapolation (REx)~\cite{krueger2021} instead penalise disagreement of the \emph{predictor} across environments; such methods are hard to beat over well-tuned empirical risk minimisation on image benchmarks~\cite{gulrajani2021}. In genomics, the standard practice is to remove batch effects before modelling, with ComBat~\cite{johnson2007} or surrogate-variable analysis~\cite{parker2014}; these are label-aware or transductive and, as we show in Section~\ref{sec:results}, batch-centring can erase disease signal when batches are unbalanced with respect to diagnosis. Our consistency loss is closest in spirit to REx, but it is formulated on the \emph{association between hidden biological units and the label} within each training batch, which (i) matches the scientific goal of a reproducible mechanism and (ii) is well defined even for the small batches typical of microarray studies.

\paragraph{Uncertainty and cell composition}
Deep ensembles~\cite{lakshminarayanan2017} and Monte-Carlo dropout~\cite{gal2016} are simple estimators of predictive uncertainty; we combine them to let the model abstain. Reference-based deconvolution (e.g.\ CIBERSORT~\cite{newman2015}) estimates cell proportions from bulk profiles but depends on platform-specific signature matrices; we use a marker-score estimate computable identically across all three cohorts.

\section{Materials and Methods}

\subsection{Cohorts and preprocessing}
\label{sec:data}

\paragraph{Discovery cohort (GSE99039)}
We obtained the 558 raw Affymetrix HG-U133\,Plus\,2.0 CEL files of GSE99039~\cite{shamir2017}, whole-blood profiles collected at two tertiary centres (L\"ubeck, ``L'', and Paris, ``TRO'') in 37 processing batches between 2008 and 2010. The sample annotation provides the diagnosis (205 idiopathic PD [IPD], 233 controls, and 120 samples with genetic PD, unaffected mutation carriers, Huntington's disease [HD], multiple-system atrophy [MSA], progressive supranuclear palsy [PSP], corticobasal degeneration [CBD], PD dementia and dystonia), sex, the authors' training/validation/test partition, UPDRS scores and Hoehn \& Yahr (H\&Y) stage for a subset of patients. All IPD patients were on dopaminergic medication. \nEarlyIPD\ IPD patients have a recorded H\&Y stage between 1 and 2, which we use as the early-stage subgroup (a recorded stage of 0, 8 or 9 in a patient is treated as missing).

\paragraph{Validation cohorts}
GSE72267~\cite{calligaris2015} contains 40 drug-naive sporadic PD patients and 19 healthy controls profiled on HG-U133A\,2.0 arrays; GSE6613~\cite{scherzer2007} contains 50 PD patients, 22 healthy controls and 33 neurological-disease controls on HG-U133A arrays. Both were generated by other laboratories on a different array generation (22,000 rather than 54,000 probe sets) and test transfer across laboratories, technologies and, for GSE72267, medication status.

\paragraph{Processing from raw data}
We re-processed all CEL files with the RMA algorithm~\cite{irizarry2003} (convolution background correction, quantile normalisation, median-polish summarisation), implemented from scratch in NumPy for the Calvin and GCOS binary CEL formats, with the Brainarray Entrez-gene chip definition (v25)~\cite{dai2005}, which summarises probes at the gene level and removes cross-hybridising probes (20,422 genes per sample). Our gene-level values agree with the authors' deposited probe-set values (median per-gene Pearson correlation 0.92 across the 558 samples), and \emph{XIST} separates reported sexes perfectly. For the two validation cohorts, which are only available as processed matrices, probe sets were mapped to Entrez genes with the GEO platform annotations (GPL96, GPL571), averaged per gene, and GSE6613 (MAS5 signal) was log$_2$-transformed and quantile-normalised. The three cohorts share 11,992 genes.

\paragraph{Label-free harmonisation}
Each cohort was standardised gene-wise ($z$-scores within the cohort) without using any label; no batch correction was applied, so that the batch problem is handled by the model and measured by the evaluation rather than removed by preprocessing.

\subsection{Pathway knowledge graph}
\label{sec:kg}
We used the Reactome human pathway annotation (NCBI gene-to-pathway mappings, all levels, release 2024~\cite{milacic2024}) and the Reactome hierarchy. Pathways with 10--200 member genes among the shared genes were retained, giving $P=\nPathways$ pathways over $G=\nGenes$ genes (\nMaskWeights gene--pathway memberships; genes without any pathway annotation are not used). A pathway adjacency $A$ links parent--child and sibling pathways in the hierarchy (\nEdges edges), with graph Laplacian $L_A=D-A$. The four mechanism systems of our hypothesis were defined by matching pathway names (mitochondrial function/oxidative phosphorylation: \sysMitochondrialN pathways; mitophagy and autophagy: \sysMitophagyN; ubiquitin--proteasome degradation: \sysUbiquitinproteasomeN; neuroinflammation and immune signalling: \sysNeuroinflammationN); these definitions are used only for post-hoc interpretation, not for training.

\subsection{\method}
\label{sec:model}

\begin{figure}[t]
  \centering
  \includegraphics[width=0.9\linewidth]{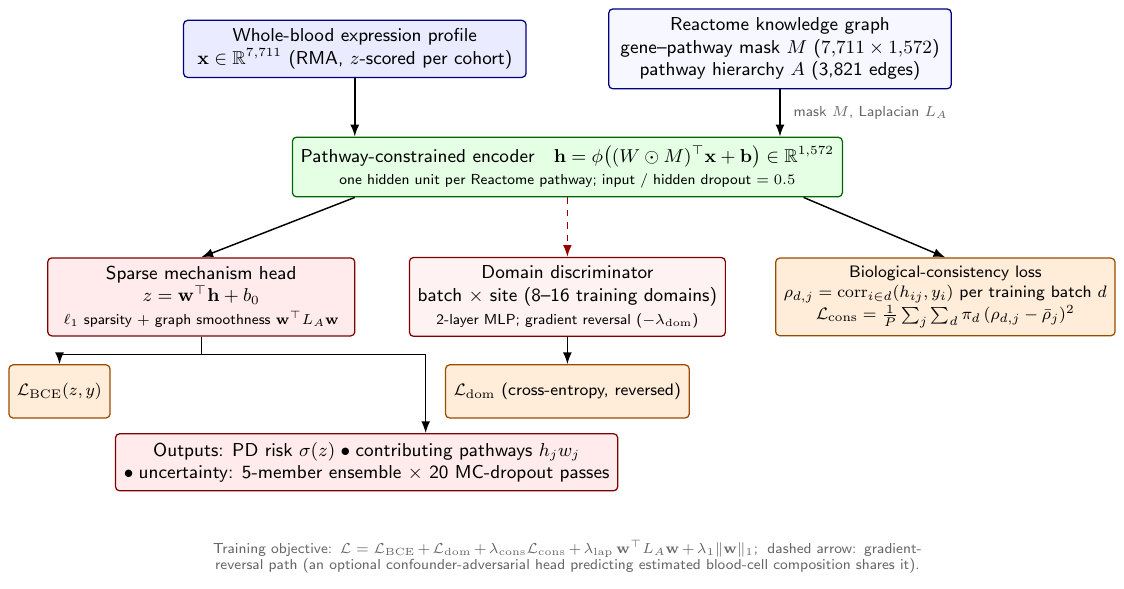}
  \caption{\method. A pathway-constrained encoder maps the expression profile to one activation per Reactome pathway. Three objectives act on this representation: the classification loss through a sparse, graph-smoothed mechanism head; a domain discriminator trained through gradient reversal; and the cross-cohort biological-consistency loss, which penalises batch-to-batch variation of the pathway--diagnosis correlations. A deep ensemble with Monte-Carlo dropout provides predictive uncertainty.}
  \label{fig:arch}
\end{figure}

Figure~\ref{fig:arch} summarises the model. Let $\mathbf{x}\in\mathbb{R}^G$ be a standardised expression profile, $y\in\{0,1\}$ its diagnosis (IPD vs.\ control) and $d\in\{1,\dots,D\}$ its training domain (the processing batch; batches with fewer than eight training samples are pooled into one pseudo-domain per site, giving $D=16$ domains on the full discovery cohort and $D=8$ per site).

\paragraph{Pathway-constrained encoder}
The hidden layer has one unit per pathway. With the binary membership mask $M\in\{0,1\}^{G\times P}$,
\begin{equation}
  \mathbf{h} = \phi\big((W\odot M)^{\top}\mathbf{x} + \mathbf{b}\big)\in\mathbb{R}^{P},
\end{equation}
so unit $j$ can only read the genes annotated to pathway $j$; $\phi$ is $\tanh$ or the identity (a hyper-parameter, see below). The masked entries are the only free parameters of the layer (\nMaskWeights instead of $G\times P\approx1.2\times10^{7}$), initialised with a fan-in that equals the pathway size. Dropout with rate 0.5 is applied to the input genes and to $\mathbf{h}$.

\paragraph{Shrunk, mechanism-aware head}
The risk logit is a linear read-out of the pathway activations, $z=\mathbf{w}^{\top}\mathbf{h}+b_0$, with an $\ell_1$ penalty $\lambda_1\|\mathbf{w}\|_1$ that shrinks the pathway weights (sparsity-inducing with a proximal optimiser; with Adam it acts as shrinkage) and a Laplacian penalty $\lambda_{\mathrm{lap}}\,\mathbf{w}^{\top}L_A\mathbf{w}=\lambda_{\mathrm{lap}}\sum_{(j,k)\in A}(w_j-w_k)^2$ that encourages neighbouring pathways in the Reactome hierarchy to carry coherent weights. Because the read-out is linear in interpretable units, the contribution of pathway $j$ to the logit of sample $i$ is exactly $h_{ij}w_j$, which we use throughout for interpretation.

\paragraph{Domain and confounder invariance}
A two-layer discriminator $q_\phi(d\mid\mathbf{h})$ is trained to predict the domain from $\mathbf{h}$, and the encoder receives its gradient through a gradient-reversal layer scaled by $\lambda_{\mathrm{dom}}$~\cite{ganin2016}, following the usual schedule $\lambda(t)=\lambda_{\mathrm{dom}}\,(2/(1+e^{-10t})-1)$ over training progress $t\in[0,1]$. The same mechanism can be attached to any measured confounder: in Section~\ref{sec:cells} we add a regression head that tries to predict estimated blood-cell composition from $\mathbf{h}$ through gradient reversal, which pushes the representation towards being uninformative of composition.

\paragraph{Cross-cohort biological-consistency loss}
Domain-adversarial training removes domain information but does not prevent the classifier from relying on associations that happen to hold in one batch only. We therefore add a loss that rewards \emph{the same mechanism being associated with the disease in every training batch}. For each domain $d$ with both classes present and $n_d\ge 6$ samples, let $\rho_{d,j}$ be the Pearson correlation, computed on the training samples of the current (full-batch, dropout-perturbed) forward pass, between the activation of pathway $j$ and the label among the samples of domain $d$, and let $\bar{\rho}_j=\sum_d\pi_d\rho_{d,j}$ with $\pi_d=n_d/\sum_{d'}n_{d'}$. The loss is the weighted variance of these associations across domains, averaged over pathways:
\begin{equation}
  \mathcal{L}_{\mathrm{cons}}=\frac{1}{P}\sum_{j=1}^{P}\sum_{d=1}^{D}\pi_d\big(\rho_{d,j}-\bar{\rho}_j\big)^2 .
\end{equation}
It is differentiable, scale-free, and zero only when every pathway's association with the diagnosis is identical in all batches. Unlike risk-extrapolation penalties on the loss, it acts on the biological representation itself, so it also shapes pathways that are not selected by the head.

\paragraph{Training objective and uncertainty}
The total objective is
\begin{equation}
  \mathcal{L}=\mathcal{L}_{\mathrm{BCE}}(z,y)+\mathcal{L}_{\mathrm{dom}}+\lambda_{\mathrm{cons}}\mathcal{L}_{\mathrm{cons}}+\lambda_{\mathrm{lap}}\mathbf{w}^{\top}L_A\mathbf{w}+\lambda_1\|\mathbf{w}\|_1 ,
\end{equation}
optimised full-batch with Adam. For prediction we train an ensemble of five networks with different seeds and perform 20 Monte-Carlo dropout passes per network~\cite{lakshminarayanan2017,gal2016}; the risk score is the mean of the 100 probabilities and the uncertainty is their standard deviation. The model, including the automatic differentiation, is implemented in NumPy (no GPU is needed; one network trains in under a minute on two CPU cores).

\paragraph{Hyper-parameters and model selection}
The loss weights were fixed a priori after a small exploration on the authors' training$\to$validation partition ($\lambda_{\mathrm{dom}}=0.3$, $\lambda_{\mathrm{cons}}=1$, $\lambda_{\mathrm{lap}}=\lambda_1=10^{-2}$, dropout 0.5, learning rate $2\times10^{-3}$). The remaining choices---the hidden non-linearity ($\tanh$ vs.\ identity), weight decay ($10^{-5}$--$10^{-2}$), number of epochs (40 or 80) and learning rate---were selected by an \emph{inner leave-batch-out} 3-fold cross-validation restricted to the authors' 293 training samples, i.e.\ the protocol of~\cite{shamir2017}, in which the folds are formed by whole batches. All candidate configurations fell within AUC 0.555--0.581 in that inner evaluation; the best (identity activation, weight decay $10^{-3}$, 40 epochs) was frozen for every experiment below, so no held-out batch, site or external cohort influenced any choice. With the identity activation the pathway units are linear projections of their member genes and the risk score is a structured linear function of the profile; $\tanh$ units gave an indistinguishable inner-CV score (0.558).

\subsection{Estimating blood-cell composition}
\label{sec:cells-method}
For each of eleven leukocyte, platelet and erythroid populations we defined 2--8 canonical marker genes (e.g.\ \emph{FCGR3B, CSF3R, CXCR2} for neutrophils; \emph{CD3E, CD3D, CD2} for T cells; \emph{CD19, MS4A1, CD79A} for B cells; \emph{NKG7, GNLY, KLRD1} for NK cells; \emph{CD14, LYZ, CSF1R} for monocytes; \emph{PPBP, PF4, ITGA2B} for platelets; \emph{HBB, ALAS2, SLC4A1} for erythroid cells) and computed a composition score as the mean gene-wise $z$-score of the markers within the cohort. The scores are label-free and platform-independent; they test whether composition differs between IPD and controls, how much of a model's score composition explains, and serve as confounders in the adversarial variant of \method.

\subsection{Experimental design}
\label{sec:design}
\paragraph{Evaluation settings}
(i)~\emph{Authors' partition}: train on the authors' training+validation samples (\nSplitTrain IPD/control) and test on their test partition (\nSplitTest), as in~\cite{shamir2017}; its \nSplitNDD other-neurodegenerative-disease samples assess specificity. (ii)~\emph{Leave-batch-out cross-validation (LBO-CV)}: 5-fold cross-validation over all 438 IPD/control samples with folds formed by whole processing batches, so that every test sample comes from an unseen batch; pooled out-of-fold predictions are evaluated overall, in the early-stage subgroup (IPD with H\&Y stage 1--2 vs.\ all controls) and per site. (iii)~\emph{Leave-site-out}: train on the samples of one centre (L: \nL, TRO: \nTRO) and test on the other. (iv)~\emph{External validation}: train on all 438 discovery samples and apply the frozen model to GSE72267 and GSE6613. All hyper-parameters are fixed before (ii)--(iv).

\paragraph{Baselines}
With identical inputs we trained an Elastic Net logistic regression~\cite{zou2005} ($C=0.1$, $\ell_1$ ratio 0.5), gradient-boosted trees (histogram-based implementation of the XGBoost algorithm~\cite{chen2016,pedregosa2011}; 300 trees, depth 3, rate 0.05), a dense MLP (256--64 units, $\ell_2$ 1.0, early stopping), a linear SVM ($C=10^{-3}$), and a gene-level re-implementation of the protocol of~\cite{shamir2017}: the 87 genes with the largest mean IPD--control difference in the training data followed by a linear SVM (``DE-signature SVM''); the published gene list itself is not re-used because it was derived from samples we hold out.

\paragraph{Statistics}
Discrimination is reported as the area under the ROC curve (AUC) with 95\% confidence intervals from 1,000 bootstrap resamples of the test samples. Group differences in scores use the Mann--Whitney $U$ test; paired comparisons of per-pathway statistics use the Wilcoxon signed-rank test.

\section{Results}
\label{sec:results}

\subsection{The batch problem in GSE99039}
\label{sec:batch}
\begin{figure*}[t]
  \centering
  \includegraphics[width=0.9\linewidth]{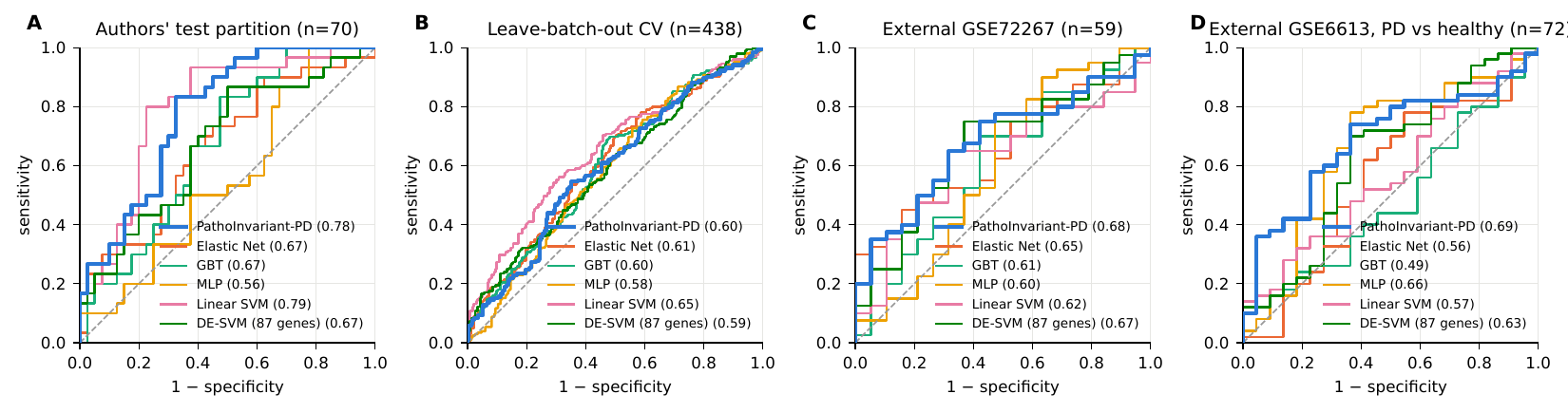}
  \caption{ROC curves. (A)~Authors' held-out test partition of GSE99039. (B)~Pooled out-of-fold predictions of leave-batch-out 5-fold cross-validation on all 438 IPD/control samples. (C, D)~Frozen models trained on all of GSE99039 applied to the external cohorts GSE72267 (HG-U133A\,2.0, drug-naive PD) and GSE6613 (HG-U133A), PD vs.\ healthy controls. Numbers in the legends are AUCs.}
  \label{fig:roc}
\end{figure*}

The 438 IPD/control samples of the discovery cohort were processed in \nBatches\ batches (median \batchMedian\ samples); \nSingleClassBatches\ of these contain only one diagnostic class. This matters for evaluation. On the authors' partition (train on training+validation, test on their test set, whose samples mostly come from batches also present in training), the strongly regularised linear SVM reaches an AUC of \splitLinearSVM\ and \method\ \splitPathoInvariantPD\ (Table~\ref{tab:main}, Figure~\ref{fig:roc}A), in line with the 0.74 reported for the original 87-gene signature~\cite{shamir2017}. However, when each gene is simply centred within its batch before training and testing, an unsupervised step frequently used as a ``batch correction'', every baseline collapses to chance or below on the same test partition (AUC \bcCmin--\bcCmax; e.g.\ linear SVM \bcZLinearSVM$\to$\bcCLinearSVM, Elastic Net \bcZElasticNet$\to$\bcCElasticNet). Centring removes the between-batch differences in class composition that a classifier can exploit, and what is left within batches carries little signal. Rather than correcting batches in preprocessing, we therefore evaluate every model on batches, sites and cohorts that it has never seen.

\begin{table*}[t]
\caption{Discrimination (AUC, 95\% bootstrap CI) of PathoInvariant-PD and baselines. Test = authors' held-out test partition of GSE99039 (train on training+validation, as in \citet{shamir2017}); LBO-CV = leave-batch-out 5-fold cross-validation on all 438 IPD/control samples; Early = held-out AUC restricted to IPD with Hoehn \& Yahr stage 1--2 vs.\ all controls; Site = train on one recruitment site and test on the other (L$\to$TRO / TRO$\to$L); GSE72267 and GSE6613 = independent external cohorts on a different array generation (PD vs.\ healthy). All models use identical inputs (7,711 pathway-annotated genes, per-cohort $z$-scored).}
\label{tab:main}
\centering\small\setlength{\tabcolsep}{3.6pt}
\begin{tabular}{lcccccc}
\toprule
Model & Test (n=70) & LBO-CV (n=438) & Early H\&Y 1--2 & Site L$\to$T / T$\to$L & GSE72267 (n=59) & GSE6613 (n=72)\\
\midrule
PathoInvariant-PD & 0.78 (0.67–0.87) & 0.60 (0.54–0.65) & 0.60 (0.53–0.68) & 0.59 / 0.64 & 0.68 (0.52–0.82) & 0.69 (0.56–0.80)\\
Elastic Net & 0.67 (0.54–0.79) & 0.61 (0.56–0.66) & 0.60 (0.52–0.68) & 0.60 / 0.60 & 0.65 (0.51–0.79) & 0.56 (0.41–0.71)\\
GBT & 0.67 (0.54–0.79) & 0.60 (0.55–0.65) & 0.59 (0.52–0.66) & 0.57 / 0.63 & 0.61 (0.43–0.75) & 0.49 (0.35–0.64)\\
MLP & 0.56 (0.41–0.69) & 0.58 (0.53–0.64) & 0.60 (0.53–0.67) & 0.56 / 0.59 & 0.60 (0.42–0.77) & 0.66 (0.51–0.80)\\
Linear SVM & 0.79 (0.68–0.90) & 0.65 (0.60–0.70) & 0.67 (0.59–0.74) & 0.61 / 0.65 & 0.62 (0.48–0.77) & 0.57 (0.43–0.70)\\
DE-SVM (87 genes) & 0.67 (0.54–0.80) & 0.59 (0.54–0.64) & 0.59 (0.52–0.67) & 0.61 / 0.66 & 0.67 (0.51–0.81) & 0.63 (0.48–0.77)\\
\bottomrule
\end{tabular}
\end{table*}

\begin{table}[t]
\caption{Ablation of the PathoInvariant-PD objective (3-member ensembles). LBO-CV and early-stage AUC on GSE99039; external AUC (PD vs.\ healthy) on GSE72267 and GSE6613. ``Random pathway mask'' keeps every pathway's size but assigns genes at random.}
\label{tab:ablation}
\centering\small
\begin{tabular}{lcccc}
\toprule
Variant & LBO-CV & Early & GSE72267 & GSE6613\\
\midrule
PathoInvariant-PD (full) & 0.60 (0.55–0.65) & 0.61 & 0.68 & 0.68\\
w/o domain adversary & 0.60 (0.55–0.65) & 0.61 & 0.68 & 0.68\\
w/o consistency loss & 0.60 (0.55–0.65) & 0.61 & 0.68 & 0.68\\
w/o graph-sparse head & 0.62 (0.57–0.67) & 0.63 & 0.66 & 0.64\\
w/o all invariance terms & 0.62 (0.57–0.67) & 0.63 & 0.65 & 0.64\\
dense encoder (no pathway mask) & 0.57 (0.52–0.62) & 0.55 & 0.65 & 0.73\\
random pathway mask & 0.60 (0.55–0.65) & 0.60 & 0.68 & 0.65\\
\midrule \emph{Sensitivity (3-member ensembles)} &  &  &  & \\
$\lambda_{\mathrm{cons}}=20$ & 0.60 (0.55–0.65) & 0.61 & 0.68 & 0.68\\
$\lambda_{\mathrm{cons}}=100$ & 0.60 (0.55–0.65) & 0.61 & 0.68 & 0.68\\
$\lambda_{\mathrm{dom}}=3$ & 0.61 (0.56–0.66) & 0.61 & 0.68 & 0.66\\
$\lambda_{\mathrm{cons}}=100,\ \lambda_{\mathrm{dom}}=3$ & 0.61 (0.55–0.66) & 0.61 & 0.67 & 0.67\\
\bottomrule
\end{tabular}
\end{table}

\subsection{Held-out batches, early-stage patients and held-out sites}
\label{sec:lbo}
With whole batches held out (LBO-CV, Table~\ref{tab:main}, Figure~\ref{fig:roc}B), discrimination drops for every method: \method\ reaches an AUC of \cvPathoInvariantPD\ (95\% CI \cvloPathoInvariantPD--\cvhiPathoInvariantPD), the Elastic Net \cvElasticNet, gradient-boosted trees \cvGradientboostedtrees, the dense MLP \cvDenseMLP, the DE-signature SVM \cvDEsignatureSVMgenes, and the linear SVM \cvLinearSVM\ (\cvloLinearSVM--\cvhiLinearSVM). The confidence intervals of all methods overlap; the linear SVM is nominally the best within-cohort method and \method\ is in the middle of the field. Restricting the positives to the \nEarlyIPD\ patients with a recorded H\&Y stage of 1--2 gives AUCs at least as high as overall (\method\ \earlyPathoInvariantPD, linear SVM \earlyLinearSVM, Elastic Net \earlyElasticNet): the signal is present, and if anything slightly stronger, in early-stage disease. Training on one site and testing on the other (Table~\ref{tab:main}, ``Site'') yields \siteLTPathoInvariantPD\ (L$\to$TRO) and \siteTLPathoInvariantPD\ (TRO$\to$L) for \method\ against \siteLTLinearSVM/\siteTLLinearSVM\ for the linear SVM. Within the discovery cohort, then, the model neither gains nor loses discrimination relative to a well-regularised linear classifier.

\subsection{External validation across laboratories and array generations}
\label{sec:external}
The picture changes when the frozen models are applied to cohorts generated elsewhere on a different array generation (Table~\ref{tab:main}, Figure~\ref{fig:roc}C--D). On GSE72267 (drug-naive patients, HG-U133A\,2.0), \method\ obtains an AUC of \extAPathoInvariantPD\ (\extAloPathoInvariantPD--\extAhiPathoInvariantPD), the DE-signature SVM \extADEsignatureSVMgenes, the Elastic Net \extAElasticNet, the linear SVM \extALinearSVM, gradient-boosted trees \extAGradientboostedtrees\ and the MLP \extADenseMLP. On GSE6613 (HG-U133A, MAS5 values, 2007), \method\ obtains \extBPathoInvariantPD\ (\extBloPathoInvariantPD--\extBhiPathoInvariantPD) for PD vs.\ healthy controls, whereas the linear SVM that was best within the discovery cohort falls to \extBLinearSVM, the Elastic Net to \extBElasticNet\ and gradient-boosted trees to \extBGradientboostedtrees; only the dense MLP (\extBDenseMLP) and the DE-signature SVM (\extBDEsignatureSVMgenes) retain part of the signal. \method\ is thus the only method whose external AUC is at or above its within-cohort held-out AUC on both cohorts, the behaviour expected from a strongly structured and shrunk model rather than from a classifier fitted to the technical factors of the training cohort (Section~\ref{sec:ablation} identifies the responsible components). The external cohorts are small (59 and 72 labelled samples), so intervals are wide and the ranking among baselines uncertain; the qualitative conclusion, that the within-cohort winner does not transfer and \method\ does, holds on both cohorts.

\begin{figure}[t]
  \centering
  \includegraphics[width=0.7\linewidth]{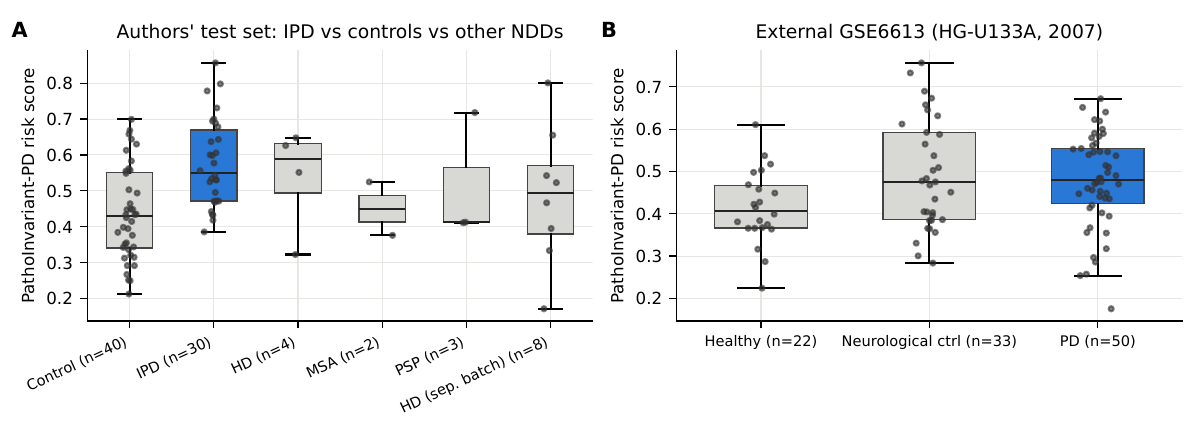}
  \caption{Specificity. (A)~\method\ risk scores on the authors' test partition for controls, IPD and other neurodegenerative diseases (HD, MSA, PSP; ``HD (sep.\ batch)'' are HD samples processed in a batch without controls). (B)~Scores in the external cohort GSE6613 for healthy controls, neurological-disease controls and PD.}
  \label{fig:spec}
\end{figure}

\paragraph{Specificity}
GSE6613 also contains 33 neurological-disease controls. \method\ does not separate PD from these (AUC \extBneuroPathoInvariantPD), and its scores for neurological controls are higher than for healthy controls (AUC \extBnhPathoInvariantPD). The same holds on the authors' test partition of GSE99039 (Figure~\ref{fig:spec}A): samples with HD, MSA, PSP or CBD receive scores between those of controls and IPD (NDD vs.\ control AUC \splitNDDctrlPathoInvariantPD, IPD vs.\ NDD \splitIPDnddPathoInvariantPD), as was reported for the original signature~\cite{shamir2017}. The signature is thus a blood correlate of neurodegeneration-associated change rather than PD-specific; all baselines behave the same way.

\subsection{Ablations}
\label{sec:ablation}
\ablationtext

\subsection{Mechanistic read-out}
\label{sec:interp}
\begin{figure*}[t]
  \centering
  \includegraphics[width=0.85\linewidth]{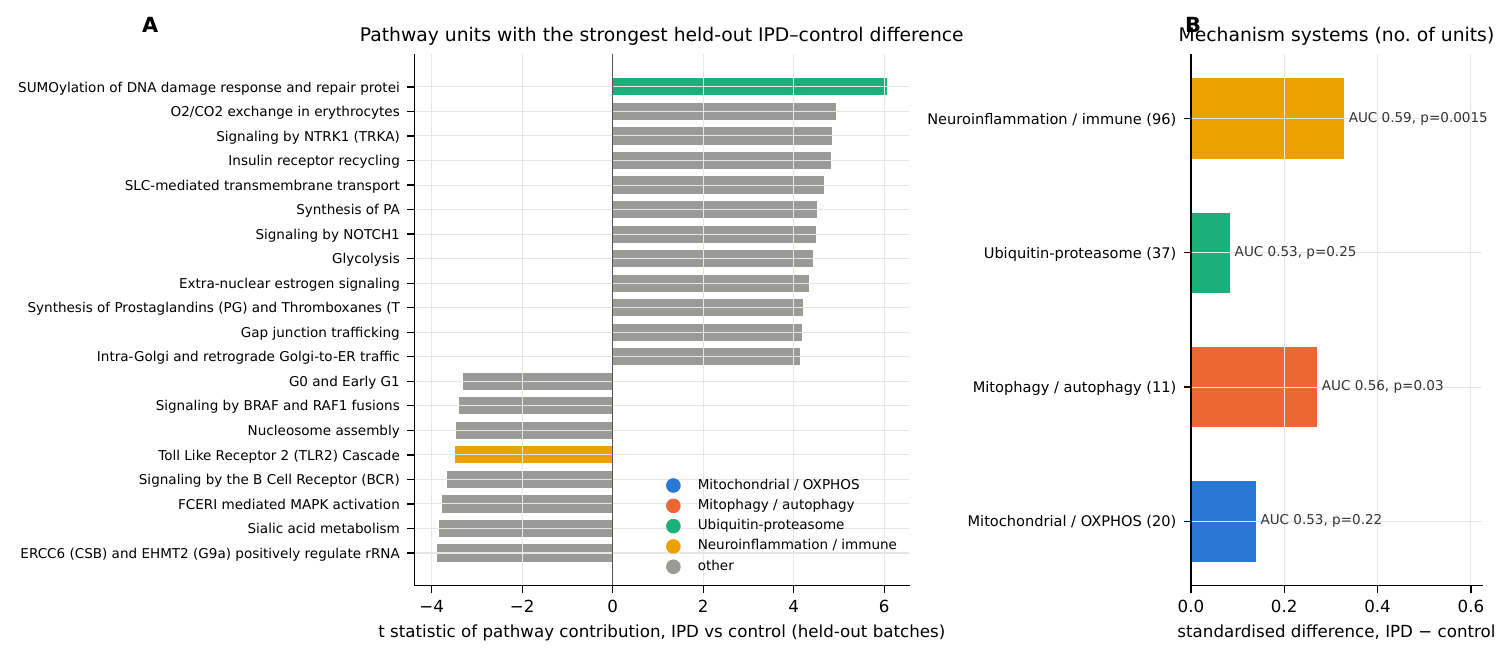}
  \caption{Mechanistic read-out of \method\ on held-out batches (pooled LBO-CV predictions). (A)~Pathway units with the strongest IPD--control difference in contribution ($t$ statistic; 12 increased, 8 decreased), coloured by hypothesised mechanism system. (B)~Summed contribution per system: standardised IPD--control difference, AUC of the system score alone and Mann--Whitney $p$.}
  \label{fig:pathways}
\end{figure*}

Because the risk score is a sum of pathway contributions $h_{ij}w_j$, the held-out predictions of LBO-CV can be decomposed into mechanisms without any post-hoc attribution method. Figure~\ref{fig:pathways}A lists the pathway units with the largest held-out IPD--control difference. Units that increase in IPD include erythrocyte gas exchange and carbonic-anhydrase chemistry, prostaglandin/thromboxane synthesis, SLC-mediated transport, NTRK1 and insulin-receptor signalling, and SUMOylation of DNA-damage-response proteins; units that decrease include Toll-like receptor~2 and B-cell receptor signalling, FCERI-mediated MAPK activation, nucleosome assembly and the G0/early-G1 cell-cycle unit, a pattern that recapitulates the reduced B-lymphocyte and innate-signalling programmes previously described in PD blood~\cite{kedmi2011,craig2021}. Aggregating the contributions of the \nPathways\ units into the four hypothesised systems (Figure~\ref{fig:pathways}B) shows that the neuroinflammation/immune system carries the largest and most significant signal (\sysNeuroinflammationN\ units, standardised difference \sysNeuroinflammationD, AUC \sysNeuroinflammationAUC, $p=\sysNeuroinflammationP$), mitophagy/autophagy a smaller one (\sysMitophagyN\ units, AUC \sysMitophagyAUC, $p=\sysMitophagyP$), while the mitochondrial/oxidative-phosphorylation (\sysMitochondrialN\ units, $p=\sysMitochondrialP$) and ubiquitin--proteasome (\sysUbiquitinproteasomeN\ units, $p=\sysUbiquitinproteasomeP$) systems contribute in the hypothesised direction but not significantly on held-out batches. The read-out is distributed rather than sparse: with Adam, the $\ell_1$ term shrinks the head weights (maximum $|w_j|=0.025$) but does not zero them, and the 50 pathways with the largest mean absolute contribution reproduce the full risk score with Pearson $r=\topKfiftyCorr$ (100 pathways: $r=\topKhundredCorr$), which we propose as the ``compact signature'' for follow-up.

\subsection{Consistency across unseen batches}
\label{sec:consistency}
\consistencytext

\subsection{Uncertainty}
\label{sec:uncertainty}
\begin{figure*}[t]
  \centering
  \includegraphics[width=0.88\linewidth]{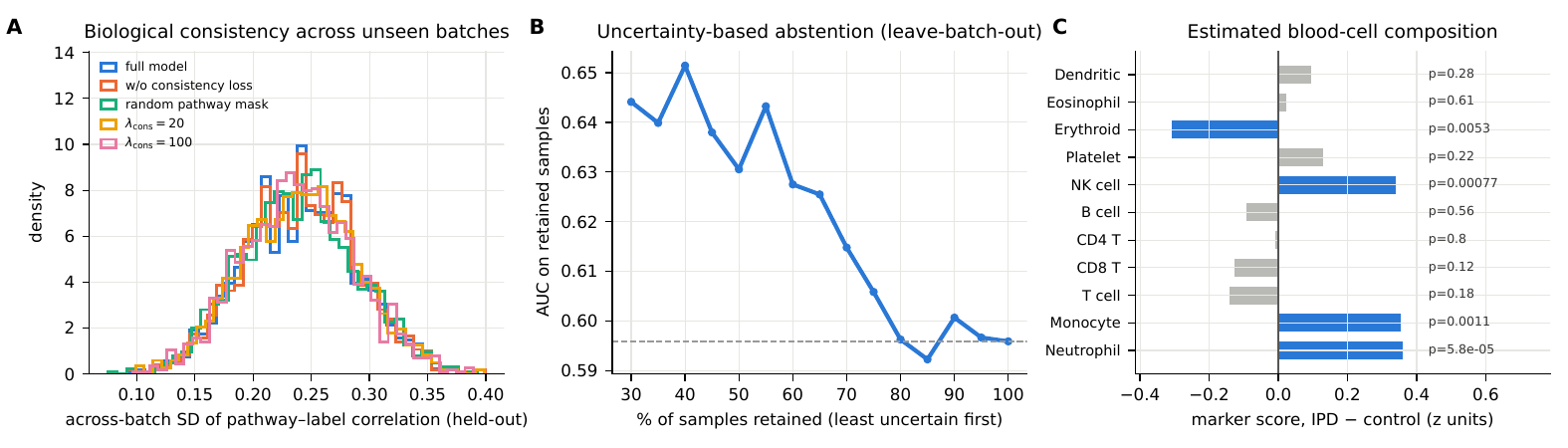}
  \caption{(A)~Biological consistency on unseen batches: for each pathway unit, the standard deviation across \consNBatches\ held-out batches of the within-batch correlation between its contribution and the diagnosis, for the full model, the model without the consistency loss, the random-mask control and the models trained with 20- and 100-fold consistency weight. (B)~Uncertainty-based abstention: held-out AUC when only the fraction of samples with the lowest ensemble/MC-dropout uncertainty is scored. (C)~Marker-based blood-cell composition scores, IPD minus control (blue: Mann--Whitney $p<0.05$); erythroid and lymphocyte scores are lower, myeloid and NK scores higher in IPD.}
  \label{fig:cons}
\end{figure*}

The ensemble/MC-dropout standard deviation is weakly but positively related to the error of the held-out prediction (Spearman $\rho=\uncErrRho$ with $|y-\hat p|$). Restricting decisions to the least uncertain samples raises the held-out AUC from \abstAUCall\ (all samples) to \abstAUCfifty\ at 50\% coverage and \abstAUCthirty\ at 30\% coverage (Figure~\ref{fig:cons}B). The gain is modest, consistent with the low signal-to-noise ratio: abstention cannot create signal that is not in the data. It nevertheless suggests a triage use.

\subsection{Blood-cell composition}
\label{sec:cells}
\cellstext

\section{Discussion}
\label{sec:discussion}

\paragraph{What the signal is, and what it is not}
Four observations frame our results. First, the disease signal in the largest public PD blood cohort is weak: with batches held out, no method exceeds an AUC of about \cvLinearSVM, and the published 0.74--0.79 is reproduced only on a partition whose test samples share batches with the training samples. Second, a conventional classifier partly learns batch structure: \nSingleClassBatches\ of the \nBatches\ batches contain a single diagnostic class, and simply centring genes within batches drives every baseline to chance. Third, eleven marker-based composition scores discriminate as well as any transcriptome-wide model on unseen batches, and the composition dependence of the learned score could not be removed adversarially; a substantial part of the blood signature of PD is therefore the neutrophil-high/lymphocyte-low shift in leukocyte composition known from cell counts and RNA-seq~\cite{craig2021,tansey2022}. Fourth, the signal that survives these controls is biologically coherent and transferable: the pathways carrying the \method\ score map onto innate-immune and B-cell receptor signalling, erythrocyte and prostaglandin chemistry, SUMOylation and, more weakly, mitophagy, and the frozen model keeps its discrimination on two external cohorts, including drug-naive patients, where the best within-cohort classifier loses most of it.

\paragraph{What the architecture contributes, and what it does not}
The transfer advantage comes from the structured, strongly shrunk encoder--head pair: a pathway-masked linear encoder with \nMaskWeights\ parameters, read out through weights shrunk and smoothed over the Reactome hierarchy. A random mask of equal sparsity matches it within the cohort but transfers less well to the older platform, and a dense encoder is unstable across cohorts. The two explicit invariance objectives, domain-adversarial training and the biological-consistency loss, are neutral in every evaluation, even with weights raised by one to two orders of magnitude, although the training objective itself responds. With 8--60 samples per batch, the within-batch pathway--diagnosis association has a standard error of about \consNoiseFloor, which equals the across-batch variability observed on unseen batches. The consistency loss homogenises associations on training batches, but the statistic it targets cannot be resolved on held-out batches of this size, and the domain discriminator is defeated by memorising small batches. The objective is therefore a tool for cohorts with large per-site sample numbers. Abstaining on the most uncertain half of the samples raises the held-out AUC only from \abstAUCall\ to \abstAUCfifty.

\paragraph{Specificity}
Other neurodegenerative diseases receive intermediate-to-high scores on both the authors' test partition and GSE6613, as for the original signature~\cite{shamir2017}: the signature indexes a neuroinflammatory/compositional state shared across neurodegeneration. A PD-specific test will require cell-resolved data or training against neurological controls, which GSE99039 does not permit.

\paragraph{Limitations}
The discovery cohort is medicated, so part of the signature may reflect dopaminergic therapy; transfer to the drug-naive GSE72267 (AUC \extAPathoInvariantPD) argues against a purely pharmacological signature without excluding it. H\&Y staging covers a subset of patients and was recorded on medication. The external cohorts are small, and GSE6613 is available only as MAS5 values, which makes external rankings uncertain. Composition is estimated from markers, not a full deconvolution. The LBO-CV and site-transfer AUCs are conservative by design, and all models were tuned modestly and only on training data.
\section{Conclusion}
We asked whether a Parkinson's-specific molecular signature can be learned from blood that remains reliable across patients, laboratories, technologies and disease stages, and answered it with a model built for that question and an evaluation that does not let batch structure stand in for biology. Re-processing the largest public PD blood cohort from raw data and evaluating with batches, sites and cohorts held out, we find a modest signal on unseen batches (AUC \cvPathoInvariantPD, comparable to a well-regularised linear classifier) that, unlike the linear classifier's, transfers to an external drug-naive cohort (\extAPathoInvariantPD) and to a decade-older array generation (\extBPathoInvariantPD); mechanism-level associations centred on innate and B-cell immune signalling; and an honest account of what blood does not yet offer: a large part of the signature is leukocyte composition, it is shared with other neurodegenerative diseases, and per-batch sample sizes are too small to verify, or reward, consistency of pathway--disease associations across batches. The pipeline and model are released as a self-contained NumPy implementation; validation on large, de novo, multi-site cohorts such as PPMI, ideally with cell-resolved data, is the natural next step.

\section*{Acknowledgment}
This work was supported by the Dubai Future Foundation RDI Program
under award 2025/DRDI0560. The views and conclusions presented in this
article are those of the authors.

\bibliographystyle{\ACMbibstyle}
\bibliography{refs}

\end{document}